%% file: main.tex
\documentclass[manuscript,screen]{acmart}
\usepackage{booktabs,multirow,makecell}
\usepackage{graphicx}
\usepackage{amsmath}
\usepackage{xspace}
\usepackage{xcolor}
\usepackage{tikz}
\usetikzlibrary{positioning,arrows.meta,fit,calc}
\providecommand{\ACMbibstyle}{ACM-Reference-Format}

\setcopyright{none}
\copyrightyear{2026}
\acmYear{2026}
\acmConference[AICCC 2026]{2026 Artificial Intelligence and Cloud Computing Conference}{December 18--21, 2026}{Tokyo, Japan}
\acmBooktitle{2026 Artificial Intelligence and Cloud Computing Conference (AICCC 2026), December 18--21, 2026, Tokyo, Japan}
\acmDOI{}
\acmISBN{}

\input{results_macros}

\newcommand{\onp}{OpenNeuroPD\xspace}
\newcommand{\zs}{\mathbf{z}_s}
\newcommand{\zp}{\mathbf{z}_p}

\begin{document}

\title{\onp: Uncertainty-Aware Differential Diagnosis of Parkinson's Disease from Blood Transcriptomes with Disentangled Representations and Conformal Abstention}

\author{Yassine Himeur$^1$, Khadija Slimani$^2$, Mohammad Abbadi$^1$, Shadi Atalla$^1$}
\affiliation{%
  \institution{$^1$College of Engineering and Information Technology, University of Dubai}
  \city{Dubai}
  \country{United Arab Emirates}
  \institution{$^2$esieaLab LDR, Higher School of Computer Science, Electronics and Automation (ESIEA)}
  \city{Paris}
  \country{France}
  }
\email{yhimeur@ud.ac.ae; khadija.slimani@esiea.fr; mabbadi@ud.ac.ae; satalla@ud.ac.ae}

\renewcommand{\shortauthors}{Himeur et al}

\begin{abstract}
Blood transcriptomic signatures can separate idiopathic Parkinson's disease (PD) from healthy controls, but the largest study's signature also scored other neurodegenerative disorders (NDDs)---Huntington's disease (HD), multiple system atrophy (MSA), progressive supranuclear palsy (PSP)---like PD ($p=0.58$). These mimics drive misdiagnosis, so such a biomarker answers the wrong question. We present \onp, a hierarchical open-world system that (i)~learns a \emph{shared neurodegeneration} latent and a \emph{PD-specific} latent, decorrelated by a cross-covariance penalty; (ii)~composes two calibrated stages---\emph{is the profile pathological?} \emph{Is the evidence PD-specific?}---into a three-way differential; and (iii)~abstains through split conformal prediction when evidence is insufficient. On GSE99039 (\NCONTROL controls, \NIPD PD, \NNdd other NDD), under repeated cross-batch and within-batch validation, we reproduce the specificity failure of closed-world classifiers (PD-vs-NDD AUROC 0.49--0.56). \onp matches the best baseline on PD-versus-control AUROC (0.61 cross-batch, 0.70 within-batch) while raising PD-vs-NDD AUROC to 0.56 and 0.63 ($p=0.001$), halving the NDD false-positive rate at 90\% control specificity (0.07 vs.\ 0.17), and, at matched decision rates, giving 4--6$\times$ fewer MSA, PSP and HD patients a confident PD label than a binary classifier. Held-out-batch calibration restores nominal coverage, and a rule-in/rule-out/refer reading of the prediction sets turns abstention into clinical triage.
\end{abstract}

\ccsdesc[500]{Computing methodologies~Supervised learning by classification}
\ccsdesc[500]{Applied computing~Bioinformatics}
\ccsdesc[300]{Computing methodologies~Neural networks}

\keywords{Parkinson's disease, differential diagnosis, blood transcriptomics, conformal prediction, selective prediction, disentangled representation learning, open-set recognition, uncertainty}

\maketitle

\input{sections/introduction}
\input{sections/related}
\input{sections/methods}
\input{sections/results}
\input{sections/discussion}
\input{sections/conclusion}

\makeatletter\@ifundefined{bibfont}{}{\renewcommand{\bibfont}{\footnotesize}}\@ifundefined{bibsep}{}{\setlength{\bibsep}{0pt}}\makeatother
\bibliographystyle{\ACMbibstyle}
\bibliography{refs}

\end{document}

%% file: results_macros.tex
\newcommand{\NCONTROL}{233\xspace}
\newcommand{\NIPD}{205\xspace}

\newcommand{\NNdd}{47\xspace}

%% file: sections/introduction.tex
\section{Introduction}

Parkinson's disease (PD) is diagnosed clinically, and the diagnosis is frequently wrong. Clinicopathological series report that only about 80\% of clinical PD diagnoses are confirmed at autopsy, and accuracy falls below 60\% in early, untreated disease~\cite{rizzo2016accuracy}. The commonest sources of error are not healthy individuals mistaken for patients, but \emph{other neurodegenerative disorders} (NDDs) whose early presentation overlaps with PD: the ``atypical parkinsonian'' syndromes multiple system atrophy (MSA), progressive supranuclear palsy (PSP) and corticobasal degeneration (CBD)~\cite{tolosa2021challenges}. A biomarker that separates PD from healthy controls but fires equally on MSA or PSP therefore answers a question that clinicians rarely ask.

Peripheral blood is a minimally invasive, repeatable biomarker matrix, and whole-blood transcriptomics has produced several PD signatures~\cite{scherzer2007molecular,calligaris2015blood,craig2021rna}. The largest such study, from the GENEPARK consortium (GEO accession GSE99039; 523 participants profiled on Affymetrix HG-U133 Plus~2 arrays), derived an 87-gene (100-probe) signature that separated idiopathic PD (IPD) from controls with an AUROC of 0.79 in validation and 0.74 in an independent test set~\cite{shamir2017blood}. The same study, however, reported a sobering negative result: when the signature was applied to the 48 participants with other NDDs (Huntington's disease, MSA, PSP, CBD and PD dementia), their classifier scores were statistically indistinguishable from those of IPD patients ($p = 0.58$). The signature detected ``something neurodegenerative'' rather than Parkinson's disease specifically. Two obstacles stand in the way: PD-versus-control training never exposes a model to other NDDs, so nothing in the objective asks it to be \emph{specific}; and the other disorders are rare in any single cohort (GSE99039 contains 8 MSA and 8 PSP samples), so a conventional multi-class classifier cannot learn them reliably and will be over-confident for exactly the patients where caution matters most~\cite{guo2017calibration,kompa2021second}.

This paper addresses the problem from a different angle. Rather than asking ``PD or not?'', we ask the clinically faithful sequence of questions: \emph{Does this blood transcriptome look pathological at all?} If so, \emph{is the evidence specific to PD, or is it the non-specific signature shared by several neurodegenerative processes?} And, crucially, \emph{is the evidence sufficient to say anything with confidence?} We instantiate this reasoning in \onp, an open-world, hierarchical diagnostic system with three components (Figure~\ref{fig:arch}):

\begin{enumerate}
\item \textbf{Disentangled transcriptomic representations.} A two-branch encoder maps a blood expression profile to a \emph{shared neurodegeneration} latent $\zs$, trained to separate controls from all patients (PD and other NDD alike) with a supervised contrastive objective~\cite{khosla2020supcon}, and a \emph{PD-specific} latent $\zp$, trained to separate PD from everything else---controls \emph{and} other NDDs. A cross-covariance orthogonality penalty, in the spirit of domain separation networks~\cite{bousmalis2016dsn}, discourages $\zp$ from re-encoding the information already captured by $\zs$.
\item \textbf{Hierarchical decision.} A first stage estimates the probability $p_1$ that the profile is pathological from $\zs$; a second stage estimates the probability $p_2$ that the evidence is PD-specific from $\zp$. The product $p_1 p_2$ is the probability of PD, $p_1(1-p_2)$ the probability of a non-PD neurodegenerative process, and $1-p_1$ the probability of a healthy profile, giving a three-way differential rather than a binary verdict.
\item \textbf{Conformal abstention.} Split conformal prediction~\cite{vovk2005algorithmic,angelopoulos2023gentle} turns the three-way probabilities into prediction \emph{sets} with a finite-sample coverage guarantee; the system commits to a diagnosis only when the set is a singleton, and otherwise abstains. An uncertain patient is therefore never automatically labelled PD.
\end{enumerate}

We evaluate \onp on GSE99039 under a strict \emph{cross-batch} protocol (whole processing batches held out) and a \emph{within-batch} protocol comparable to the original study, each repeated five times, and test transfer to independent cohorts on an older array generation, including one with Alzheimer's disease, PSP, MSA and CBD samples never seen in training~\cite{scherzer2007molecular}.

\paragraph{Contributions and originality.} Existing blood-transcriptome work trains closed-world PD-versus-control classifiers and, at best, checks other NDDs post hoc; generic multi-class classifiers see the mimics but entangle the shared and the specific signal and give no guarantee on when to trust a label (Table~\ref{tab:positioning}). \onp differs in three ways. (i)~It is, to our knowledge, the first blood-based PD model whose \emph{training objective} separates the evidence shared by neurodegenerative processes from the evidence specific to PD, so that specificity against mimics is learned rather than hoped for. (ii)~It turns that decomposition into a \emph{hierarchical three-way differential} in which a confident PD label requires two independently learned pieces of evidence. (iii)~It wraps the differential in \emph{distribution-free abstention}, and we show how the resulting prediction sets support a three-tier clinical triage (rule in, rule out, refer) and how batch-level and class-conditional calibration control coverage under laboratory shift. Empirically, we replicate the specificity failure of the original signature and then show that \onp reduces confident false PD labels on MSA, PSP and HD four- to six-fold at matched decision rates without losing PD-versus-control discrimination, that this holds when Huntington's disease is down-weighted or removed from training, and where it does not yet hold (cross-platform transfer). Code and every out-of-fold prediction are released.

%% file: sections/related.tex
\section{Background and Related Work}

\subsection{Blood transcriptomic signatures of Parkinson's disease}
Scherzer et al.~\cite{scherzer2007molecular} reported the first whole-blood signature of early PD (GSE6613; 50 PD, 22 controls, 33 other neurological disorders), and smaller studies followed~\cite{calligaris2015blood}. The GENEPARK study~\cite{shamir2017blood} (GSE99039) remains the largest array-based cohort; its 87-gene classifier replicated in an independent test set (AUROC 0.74) and implicated mitochondrial, oxidative and ubiquitin--proteasome pathways, but did not separate IPD from the 48 patients with other NDDs. RNA-sequencing of the PPMI cohort confirmed that the whole-blood PD signal is dominated by immune-cell programmes and modest in effect size~\cite{craig2021rna}. Across this literature evaluation has been \emph{closed-world}, with other neurodegenerative conditions absent or checked only post hoc (Table~\ref{tab:positioning}).

\subsection{Shared and specific representations}
Domain separation networks~\cite{bousmalis2016dsn} learn shared and private encoders and enforce their independence with a soft orthogonality penalty. Because unsupervised disentanglement is not identifiable without inductive bias or supervision, we use \emph{weak supervision} from two clinically meaningful label partitions (healthy vs.\ pathological; PD vs.\ non-PD), each driving one branch through a supervised contrastive loss~\cite{khosla2020supcon}, plus a cross-covariance penalty between the branches. Neurodegenerative diseases share molecular hallmarks such as proteostasis failure, mitochondrial dysfunction and neuro-inflammation, so a shared-pathology latent has a plausible biological reading.

\subsection{Abstention, calibration and open-set recognition}
Conformal prediction~\cite{vovk2005algorithmic} converts any scoring model into prediction sets with a finite-sample, distribution-free coverage guarantee under exchangeability; the split variant needs only a held-out calibration set and suits small clinical cohorts. Class-conditional (Mondrian) and adaptive variants trade set size for per-class validity~\cite{angelopoulos2023gentle}, and conformal methods have been proposed for clinical models precisely because they make abstention principled~\cite{kompa2021second}. Selective classification studies the trade-off between coverage and the risk incurred on decided cases~\cite{geifman2017selective}; open-set recognition asks a model to reject classes unseen in training~\cite{scheirer2013openset}. Our setting is a hybrid---some mimics are seen in small numbers during training, others only at test time---and the clinically important failure is a specific one: a confident PD label on a patient with a different disease. We evaluate that failure directly and report calibration~\cite{brier1950verification,naeini2015ece,guo2017calibration}.

\begin{table}[!t]
\caption{Positioning of \onp relative to existing families of methods. \checkmark: property provided by design; $\circ$: partially or post hoc only; --: not provided.}
\label{tab:positioning}
\centering\footnotesize
\setlength{\tabcolsep}{4pt}
\begin{tabular}{lccccc}
\toprule
Approach & \makecell{Specific vs.\\NDD mimics} & \makecell{Shared/specific\\evidence separated} & \makecell{Three-way\\differential} & \makecell{Distribution-free\\abstention} & \makecell{Cross-batch\\evaluation} \\
\midrule
Closed-world blood signatures~\cite{scherzer2007molecular,calligaris2015blood,shamir2017blood,craig2021rna} & $\circ$ & -- & -- & -- & $\circ$ \\
Multi-class classifiers including mimics (LR, MLP) & $\circ$ & -- & \checkmark & -- & -- \\
Shared/private representation learning~\cite{bousmalis2016dsn} & -- & \checkmark & -- & -- & -- \\
Open-set rejection by confidence thresholds~\cite{scheirer2013openset} & $\circ$ & -- & -- & -- & -- \\
Conformal prediction in clinical models~\cite{kompa2021second,angelopoulos2023gentle} & -- & -- & $\circ$ & \checkmark & -- \\
\textbf{\onp (this work)} & \checkmark & \checkmark & \checkmark & \checkmark & \checkmark \\
\bottomrule
\end{tabular}
\end{table}

%% file: sections/methods.tex
\section{Methods}

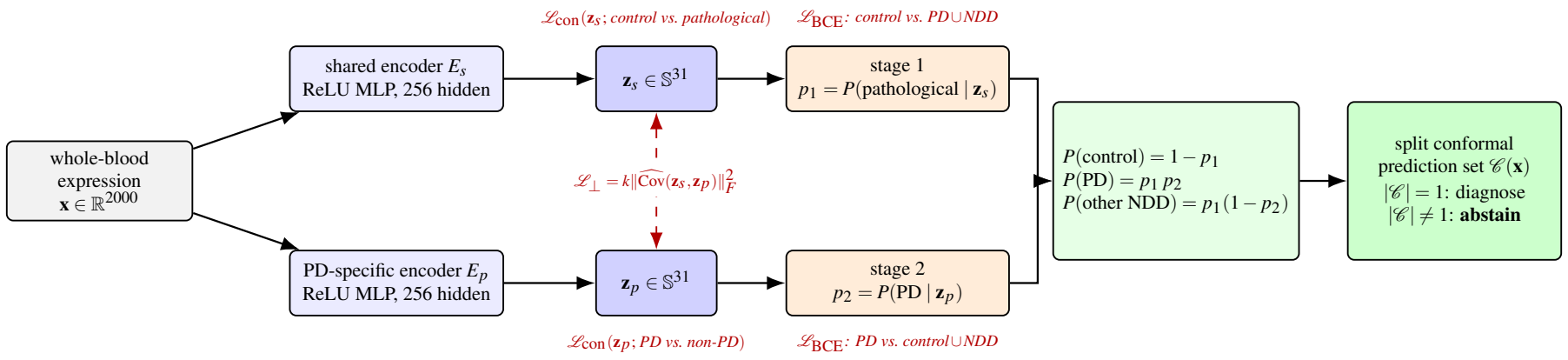
\begin{figure}[!t]
\centering
\resizebox{0.74\linewidth}{!}{%
\begin{tikzpicture}[
  font=\scriptsize, >=Latex,
  box/.style={draw, rounded corners=2pt, align=center, minimum height=0.7cm, inner sep=3pt, line width=0.5pt},
  enc/.style={box, fill=blue!8, minimum width=2.3cm},
  lat/.style={box, fill=blue!18, minimum width=1.3cm},
  head/.style={box, fill=orange!15, minimum width=2.4cm},
  dec/.style={box, fill=green!10, minimum width=2.3cm},
  loss/.style={text=red!70!black, font=\tiny\itshape, align=center, inner sep=1pt},
  arr/.style={->, line width=0.6pt}]
\node[box, fill=gray!10, minimum width=2.0cm] (x) at (0,0) {whole-blood\\expression\\$\mathbf{x}\in\mathbb{R}^{2000}$};
\node[enc] (Es) at (3.2,1.1) {shared encoder $E_s$\\ReLU MLP, 256 hidden};
\node[enc] (Ep) at (3.2,-1.1) {PD-specific encoder $E_p$\\ReLU MLP, 256 hidden};
\node[lat] (zs) at (6.0,1.1) {$\zs\in\mathbb{S}^{31}$};
\node[lat] (zp) at (6.0,-1.1) {$\zp\in\mathbb{S}^{31}$};
\node[head] (h1) at (8.6,1.1) {stage 1\\$p_1=P(\text{pathological}\mid\zs)$};
\node[head] (h2) at (8.6,-1.1) {stage 2\\$p_2=P(\text{PD}\mid\zp)$};
\node[dec, minimum height=1.7cm, align=left] (fact) at (11.6,0) {$P(\text{control})=1-p_1$\\$P(\text{PD})=p_1\,p_2$\\$P(\text{other NDD})=p_1(1-p_2)$};
\node[dec, fill=green!20, minimum height=1.7cm] (cp) at (14.6,0) {split conformal\\prediction set $\mathcal{C}(\mathbf{x})$\\[1pt]$|\mathcal{C}|=1$: diagnose\\$|\mathcal{C}|\neq1$: \textbf{abstain}};
\draw[arr] (x) -- (Es); \draw[arr] (x) -- (Ep);
\draw[arr] (Es) -- (zs); \draw[arr] (Ep) -- (zp);
\draw[arr] (zs) -- (h1); \draw[arr] (zp) -- (h2);
\draw[arr] (h1.east) -- ++(0.3,0) |- (fact.west);
\draw[arr] (h2.east) -- ++(0.3,0) |- (fact.west);
\draw[arr] (fact) -- (cp);
\draw[<->, dashed, red!70!black, line width=0.5pt] (zs.south) -- (zp.north);
\node[loss, fill=white] at (6.0,0) {$\mathcal{L}_{\perp}=k\|\widehat{\mathrm{Cov}}(\zs,\zp)\|_F^2$};
\node[loss] at (6.0,1.75) {$\mathcal{L}_{\mathrm{con}}(\zs;\,\text{control vs.\ pathological})$};
\node[loss] at (6.0,-1.75) {$\mathcal{L}_{\mathrm{con}}(\zp;\,\text{PD vs.\ non-PD})$};
\node[loss] at (8.6,1.75) {$\mathcal{L}_{\mathrm{BCE}}$: control vs.\ PD$\,\cup\,$NDD};
\node[loss] at (8.6,-1.75) {$\mathcal{L}_{\mathrm{BCE}}$: PD vs.\ control$\,\cup\,$NDD};
\end{tikzpicture}}
\caption{\onp. Two encoders map a blood transcriptome to a shared-neurodegeneration latent $\zs$ and a PD-specific latent $\zp$. Each latent is shaped by a supervised contrastive loss on its own label partition and by a stage-specific binary head; a cross-covariance penalty discourages redundancy between the branches. The two stage probabilities are composed hierarchically into a three-way differential, and split conformal prediction decides whether the evidence supports a single diagnosis or whether the system should abstain.}
\label{fig:arch}
\end{figure}

\subsection{Data}
\label{sec:data}
\textbf{Primary cohort.} GSE99039~\cite{shamir2017blood} contains 558 whole-blood profiles on Affymetrix HG-U133 Plus~2 arrays (54,675 probe sets), RMA-summarised, log$_2$-transformed and quantile-normalised by the depositors. Annotations give diagnosis, sex and processing batch (37 batches at two sites). The \emph{core} cohort used for model development comprises \NCONTROL healthy controls (class~0), \NIPD idiopathic PD patients (class~1) and \NNdd patients with another neurodegenerative disorder (class~2): Huntington's disease (HD, $n$=27, of whom 8 were processed in HD-dedicated batches), MSA ($n$=8), PSP ($n$=8), CBD ($n$=2) and PD with dementia (PDD, $n$=2). Following the original study we evaluate class~2 as a group; the individual disorders are far too small for stand-alone diagnosis and are reported only as per-group false-positive rates. Five further groups never enter training and serve as \emph{secondary probes}: genetic PD (GPD, $n$=41; PARKIN, PINK1, LRRK2, ATP13A2 or SNCA carriers), unaffected mutation carriers ($n$=22), dopa-responsive dystonia (DRD, $n$=6; a non-degenerative PD mimic), unspecified atypical parkinsonism ($n$=3) and vascular dementia ($n$=1).

\textbf{External cohorts.} GSE6613~\cite{scherzer2007molecular} (HG-U133A, 22,283 probe sets; MAS5-scaled values that we log$_2$-transformed) contains 50 PD, 22 controls, 23 Alzheimer's disease (AD), 6 PSP, 2 MSA, 1 CBD and 1 essential-tremor sample---the only public blood cohort with atypical parkinsonism and, in AD, a disorder absent from training. GSE72267~\cite{calligaris2015blood} (HG-U133A\_2; 40 drug-na\"{\i}ve PD, 19 controls) serves as a PD-versus-control transfer check and as a second training cohort in the multi-cohort analysis.

\textbf{Gene-level matrices.} Probe sets were mapped to genes with the GEO GPL570 annotation; probe sets mapping to several genes were discarded, and for each gene the probe set with the highest mean intensity was retained (the \emph{maxMean} rule~\cite{miller2011collapserows}), giving 20,848 genes in GSE99039. For the cross-platform analyses the same procedure was applied to the 22,277 probe sets common to all three platforms, giving 12,502 shared genes.

\subsection{Problem formulation}
Let $\mathbf{x}\in\mathbb{R}^{d}$ be a standardised expression profile and $y\in\{0,1,2\}$ its diagnostic class (control, PD, other NDD). Two binary partitions of $y$ define the two stages: the \emph{pathology} label $a=\mathbb{1}[y>0]$ and the \emph{PD-specificity} label $b=\mathbb{1}[y=1]$. The aim is a predictor that outputs a calibrated three-way distribution over $y$, separates PD-specific evidence from evidence that merely indicates neurodegeneration, and can abstain. The setting is open-world: class~2 is heterogeneous and sparsely sampled, and at deployment the model meets disorders (e.g.\ AD) never seen in class~2.

\subsection{Disentangled two-branch encoder}
Two encoders with identical architecture (linear--ReLU--linear, 256 hidden units, 32 output units, followed by $\ell_2$ normalisation onto the unit sphere) produce the shared latent $\zs=E_s(\mathbf{x})$ and the PD-specific latent $\zp=E_p(\mathbf{x})$. Linear heads give the stage logits $\ell_1=\mathbf{w}_1^{\top}\zs+c_1$ and $\ell_2=\mathbf{w}_2^{\top}\zp+c_2$, with $p_1=\sigma(\ell_1)$ and $p_2=\sigma(\ell_2)$. Training minimises
\begin{equation}
\begin{split}
\mathcal{L}={}&\mathcal{L}_{\mathrm{BCE}}(\ell_1,a)+\mathcal{L}_{\mathrm{BCE}}(\ell_2,b)
+\lambda_{\mathrm{con}}\big[\mathcal{L}_{\mathrm{con}}(\zs,a)+\mathcal{L}_{\mathrm{con}}(\zp,b)\big]\\
&+\lambda_{\perp}\,k\,\big\|\widehat{\mathrm{Cov}}(\zs,\zp)\big\|_F^2 ,
\end{split}
\label{eq:loss}
\end{equation}
where $\mathcal{L}_{\mathrm{con}}$ is the supervised contrastive loss~\cite{khosla2020supcon} with temperature $\tau=0.1$,
\begin{equation}
\mathcal{L}_{\mathrm{con}}(\mathbf{Z},\mathbf{u})=\frac{1}{n}\sum_{i}\frac{1}{|P(i)|}\sum_{j\in P(i)}\Big[\log\!\!\sum_{m\neq i}e^{\mathbf{z}_i^{\top}\mathbf{z}_m/\tau}-\frac{\mathbf{z}_i^{\top}\mathbf{z}_j}{\tau}\Big],
\end{equation}
$P(i)=\{j\neq i: u_j=u_i\}$ is the set of positives of anchor $i$ under partition $\mathbf{u}$, $\widehat{\mathrm{Cov}}(\zs,\zp)$ is the $k\times k$ empirical cross-covariance of the two latents within a mini-batch ($k=32$), and the factor $k$ makes the penalty scale-free in the latent dimension. The contrastive terms pull controls away from \emph{all} patients in the shared space and PD patients away from controls \emph{and} other NDDs in the specific space; the cross-covariance term, a soft version of the subspace-orthogonality constraint of domain separation networks~\cite{bousmalis2016dsn}, prevents $E_p$ from re-learning $E_s$. Samples are weighted by inverse class frequency (capped at 3) so that the 47 class-2 samples, the hard negatives of stage~2, are not swamped. $\lambda_{\mathrm{con}}=\lambda_{\perp}=1$ were fixed a priori.

\subsection{Hierarchical differential and decision rule}
The stage probabilities are composed as
\begin{equation}
P(y{=}0\mid\mathbf{x})=1-p_1,\quad P(y{=}1\mid\mathbf{x})=p_1p_2,\quad P(y{=}2\mid\mathbf{x})=p_1(1-p_2),
\label{eq:hier}
\end{equation}
so that a PD label requires \emph{two} pieces of evidence---a pathological shared profile \emph{and} PD-specific evidence---while an elevated shared signal without PD-specific evidence is routed to ``other neurodegenerative disorder''. Section~\ref{sec:ablation} tests whether the decorrelation of the branches matters empirically.

\subsection{Conformal abstention}
We use split conformal prediction~\cite{angelopoulos2023gentle}. In every training fold, 25\% of the training samples are set aside as a calibration set $\mathcal{D}_{\mathrm{cal}}$ that is never used for fitting. With the non-conformity score $s(\mathbf{x},y)=1-\hat P(y\mid\mathbf{x})$, the calibrated threshold is the $\lceil(n_{\mathrm{cal}}+1)(1-\alpha)\rceil/n_{\mathrm{cal}}$ empirical quantile $\hat q_\alpha$ of the calibration scores, and the prediction set for a new profile is $\mathcal{C}_\alpha(\mathbf{x})=\{y: \hat P(y\mid\mathbf{x})\ge 1-\hat q_\alpha\}$. Under exchangeability, $P\big(y\in\mathcal{C}_\alpha(\mathbf{x})\big)\ge 1-\alpha$ marginally~\cite{vovk2005algorithmic}. The decision rule is: report the single diagnosis if $|\mathcal{C}_\alpha|=1$, otherwise abstain. A \emph{confident PD label} is the event $\mathcal{C}_\alpha(\mathbf{x})=\{1\}$. We use the pooled (marginal) quantile as the main variant and class-conditional (Mondrian~\cite{vovk2005algorithmic}) thresholds, which guarantee coverage separately for each class, as an operating option (Section~\ref{sec:triage}). Because $\alpha$ is a user-chosen risk level, we report $\alpha$ sweeps rather than a single operating point.

\subsection{Implementation}
The encoder, losses and optimiser are implemented in pure NumPy on a small reverse-mode automatic-differentiation engine (about 200 lines) whose gradients were verified against central finite differences (maximum relative error $3.5\times10^{-7}$). Models are trained with Adam (learning rate $10^{-3}$, weight decay $10^{-3}$, mini-batches of 128, 150 epochs) with Gaussian input noise ($\sigma=0.1$) as the only augmentation; each fold's \onp prediction averages the stage probabilities of three independently initialised encoders before Eq.~\eqref{eq:hier}. Hyper-parameters were fixed after inspecting training stability on one preliminary split and never tuned on an evaluation fold. Baselines use scikit-learn. One \onp fold trains in under a minute on two CPU cores.

\subsection{Evaluation protocol}
\label{sec:protocol}
\textbf{Feature processing inside the folds.} Within every training fold the 2,000 genes with the highest variance across the training samples are selected and standardised with training means and standard deviations; both operations are label-free and re-estimated in each fold, so nothing leaks from held-out samples. Batch mean-centring was discarded after a pilot: with class composition differing strongly across batches, it removed most of the disease signal together with the batch signal.

\textbf{Two cross-validation protocols.} (i)~\emph{Cross-batch}: five-fold stratified \emph{group} cross-validation in which the 37 processing batches are the groups, so that every test sample comes from a batch the model has never seen---the stricter and, we argue, more deployment-relevant protocol~\cite{leek2010batch}. (ii)~\emph{Within-batch}: five-fold stratified cross-validation without grouping, comparable to the original study's design in which training, validation and test sets shared batches~\cite{shamir2017blood}. Each protocol is repeated five times ($5\times5$ = 25 fits per model); metrics are computed on the pooled out-of-fold predictions of each repeat and reported as mean $\pm$ SD over repeats. The secondary groups receive fold- and repeat-averaged predictions from every fold model.

\textbf{Baselines and ablations.} (a)~\emph{Closed-world binary classifiers} trained on controls and IPD only, as in the original study, with $\ell_2$-regularised logistic regression (LR, $C=0.05$, class-balanced), a 500-tree random forest and an RBF support-vector machine with Platt scaling; (b)~\emph{flat three-class} models that see class~2 during training: multinomial LR and a (256,32) multilayer perceptron; (c)~ablations of \onp: without the orthogonality penalty ($\lambda_\perp=0$), without the contrastive terms ($\lambda_{\mathrm{con}}=0$), and a \emph{flat} variant whose two latents are concatenated and fed to one three-class softmax head. All models share folds, features and the conformal procedure.

\textbf{Metrics.} We report AUROC for IPD vs.\ control and, separately, for IPD vs.\ other NDD (PD probability as score); IPD sensitivity and per-group false-positive rate (FPR) at the threshold giving 90\% specificity on controls; the Mann--Whitney test of IPD versus NDD scores (the analysis in which the original signature gave $p=0.58$); Brier score~\cite{brier1950verification} and expected calibration error (ECE, 10 bins)~\cite{naeini2015ece}; and, for abstention, empirical coverage, the fraction decided, the fraction of each group given a confident PD label, the precision of confident PD labels and selective accuracy across $\alpha\in\{0.05,\dots,0.4\}$. Risk--coverage curves~\cite{geifman2017selective} rank samples by maximum class probability and report, for the most confident fraction of patients, the three-way error, the fraction of decided NDD patients labelled PD and the fraction of wrong PD labels.

\textbf{External transfer.} For GSE6613 and GSE72267 the models are trained once on the full core cohort (75\%/25\% fit/calibration split, five repeats) using the 2,000 most variable of the 12,502 shared genes, and each cohort is standardised gene-wise \emph{within itself}---a label-free alignment that removes platform and laboratory offsets but no between-sample information.

\textbf{Robustness and operating analyses.} Four further analyses use the cross-batch protocol and the same folds. (a)~\emph{Mimic composition}: because 27 of the 47 class-2 samples are HD, we report IPD-versus-\emph{atypical} metrics (MSA, PSP, CBD, PDD; HD excluded) and train two variants: \emph{mimic re-weighting}, in which the class-2 sample weights are redistributed across disorders in proportion to $n_g^{-1/2}$ (tempered inverse frequency, so HD's share of class-2 weight falls from 57\% to about 38\% while the class total is unchanged), and \emph{leave-HD-out}, in which HD is removed from training and calibration and scored as an unseen disorder. (b)~\emph{Batch-level calibration}: the calibration set is formed from whole training batches (one quarter of them, chosen by stratified group splitting) rather than random samples, so that calibration and test samples are exchangeable at the batch level~\cite{barber2023beyond}. (c)~\emph{Triage}: each prediction set is read as one of three tiers---\emph{rule in} ($\mathcal{C}=\{\text{PD}\}$), \emph{rule out} (PD$\notin\mathcal{C}$) or \emph{refer} (PD in a set with another class)---with pooled or class-conditional thresholds. (d)~\emph{Multi-cohort training}: GSE72267 (PD and controls, HG-U133A\_2) is added to the training set, each cohort standardised within itself, and the model is evaluated on GSE6613.

\textbf{Interpretation.} \onp was refit on the full core cohort (three seeds) and integrated gradients of $\ell_1$ and $\ell_2$ with respect to the standardised input were computed from the cohort-mean baseline. The 200 genes with the largest mean absolute attribution per branch, and the 200 genes most \emph{preferentially} attributed to one branch (difference of within-branch percentile ranks), were tested for Reactome over-representation~\cite{gillespie2022reactome} (hypergeometric test against the 2,000-gene universe, sets of 8--500 genes, Benjamini--Hochberg FDR).

%% file: sections/results.tex
\section{Results}
\label{sec:results}

\subsection{Replicating the specificity problem}
\label{sec:replication}
\begin{figure}[!t]
\centering
\includegraphics[width=0.7\linewidth]{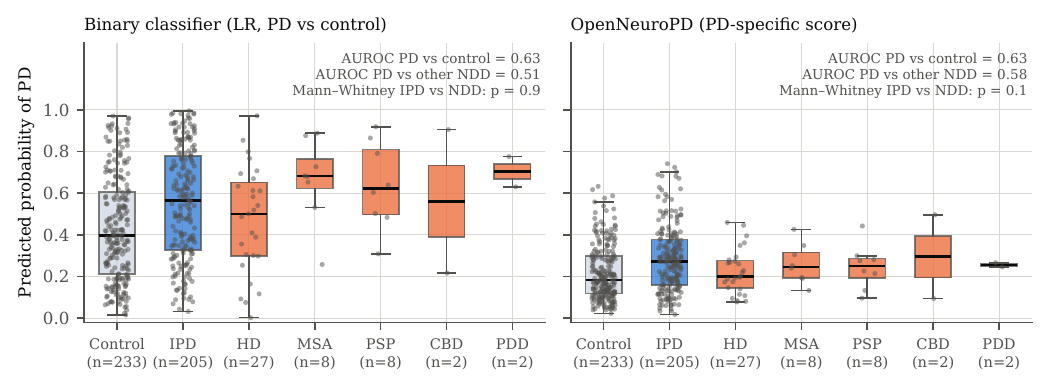}
\caption{Out-of-fold PD probability per diagnostic group under the cross-batch protocol (averaged over the five repeats). Left: a binary PD-versus-control classifier scores other neurodegenerative disorders at least as high as IPD. Right: the \onp PD probability $p_1p_2$ places MSA, PSP and HD below IPD. Boxes show the inter-quartile range and median; points are individual patients.}
\label{fig:scores}
\end{figure}

Figure~\ref{fig:scores} reproduces the observation that motivated this work with out-of-fold predictions. A logistic-regression classifier trained on controls and IPD only---the closed-world design of the original study---assigns \emph{higher} PD probabilities to patients with HD, MSA, PSP, CBD and PDD than to IPD patients: under the cross-batch protocol its IPD-versus-NDD AUROC is 0.51 and the Mann--Whitney comparison of IPD and NDD scores gives $p=0.90$; under the within-batch protocol, 0.56 and $p=0.13$ (Table~\ref{tab:main}). Random-forest and SVM classifiers behave the same way. This is the $p=0.58$ phenomenon of Shamir et al.~\cite{shamir2017blood}, and not an artefact of a particular learner: a classifier that has only ever had to separate PD from health learns the component of the blood transcriptome common to neurodegeneration and has no incentive to go further.

\subsection{Discrimination and specificity}
\label{sec:discrimination}

\begin{table}[!t]
\caption{Main results: cross-batch protocol (whole processing batches held out; $5\times5$-fold, mean $\pm$ SD over repeats) with the within-batch protocol in parentheses. AUROC uses the PD probability as score. Sensitivity and false-positive rate (FPR) are measured at the threshold giving 90\% specificity on controls; $p$ is the pooled Mann--Whitney test comparing PD scores of IPD and other-NDD patients; ECE is the expected calibration error of the PD probability. Binary baselines are trained on controls and IPD only.}
\label{tab:main}
\centering\small
\input{tables/tab_main_both}
\end{table}

\textbf{The PD-versus-control signal in whole blood is modest and sensitive to batch} (Table~\ref{tab:main}). With whole batches held out, no model exceeds an AUROC of 0.62 for IPD versus control (\onp 0.614\,$\pm$\,0.021, LR 0.618\,$\pm$\,0.027); when batches are shared between training and test the same models reach 0.69--0.70, in line with the 0.74 reported for the original test set, which also shared batches with training. The gap of roughly 0.08 AUROC is the price of batch-level generalisation and is the number that should inform expectations for deployment~\cite{leek2010batch}. \onp does not buy its specificity with PD-versus-control performance: its AUROC is within one standard deviation of the best baseline under both protocols, and its sensitivity at 90\% control specificity (0.18 cross-batch, 0.29 within-batch) is comparable to the baselines' (0.19--0.21 and 0.24--0.31).

\textbf{Seeing other NDDs during training is necessary but not sufficient for specificity.} Flat three-class models that include class~2 as a training target improve IPD-versus-NDD discrimination over the binary classifiers (cross-batch: 0.55 for both LR and MLP versus 0.49--0.52; within-batch: 0.59--0.63 versus 0.50--0.56) and reduce the NDD false-positive rate at 90\% control specificity from 0.17 to 0.13--0.14 (cross-batch) and from 0.23 to 0.16--0.20 (within-batch). \onp goes further on the specificity axis: the IPD-versus-NDD AUROC rises to 0.564\,$\pm$\,0.032 (cross-batch) and 0.628\,$\pm$\,0.021 (within-batch), and the NDD false-positive rate at 90\% control specificity falls to 0.07 (cross-batch) and 0.14 (within-batch), i.e.\ 2.4$\times$ and 1.7$\times$ lower than the binary classifier and 1.9$\times$ and 1.2$\times$ lower than three-class LR. The Mann--Whitney comparison that gave $p=0.58$ in the original study gives $p=0.001$ for \onp under the within-batch protocol ($p=0.10$ cross-batch, where all models are weaker). Broken down by disorder under the cross-batch protocol, \onp labels 4\% of HD, 8\% of MSA and 8\% of PSP patients as PD at that operating point, against 10\%, 28\% and 25\% for the binary classifier and 11\%, 10\% and 28\% for three-class LR (CBD and PDD, two patients each, are too small to interpret).

\begin{figure}[!t]
\centering
\includegraphics[width=0.7\linewidth]{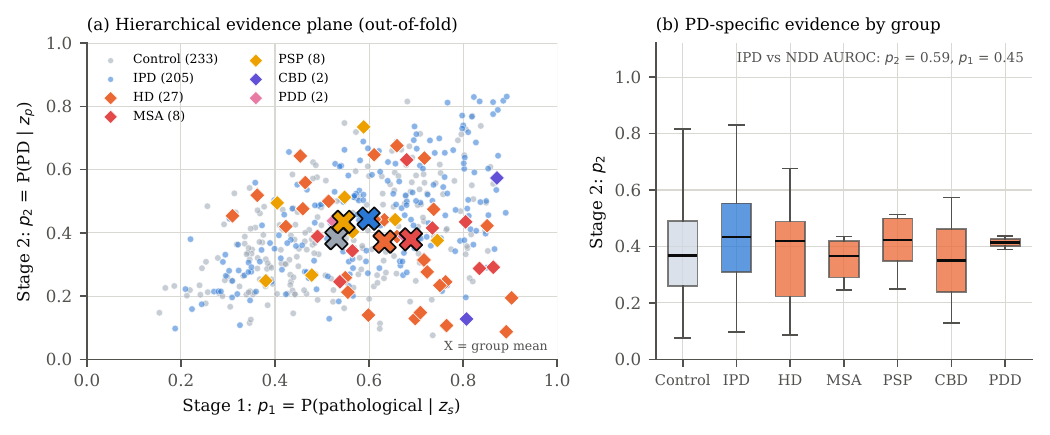}
\caption{The hierarchical evidence plane (cross-batch protocol, out-of-fold, averaged over repeats). (a) Stage-1 probability of a pathological profile against stage-2 PD-specific probability; crosses mark group means. Other NDDs have the strongest shared-pathology evidence and weaker PD-specific evidence than IPD. (b) Distribution of the PD-specific stage-2 probability by group.}
\label{fig:plane}
\end{figure}

\textbf{The hierarchy behaves as designed.} Figure~\ref{fig:plane} shows every core sample in the $(p_1,p_2)$ plane. Controls sit at low $p_1$; other-NDD patients have the \emph{highest} stage-1 (shared pathology) scores of all groups---in the shared latent, IPD is actually less ``pathological'' than HD, MSA or PSP (IPD-versus-NDD AUROC of $p_1$ = 0.45)---while IPD patients have the highest stage-2 scores (AUROC of $p_2$ = 0.59). The two branches carry different information, and it is the second that separates PD from its mimics; the absolute separation is small, however, and overlapping distributions are the rule---exactly the situation in which abstention matters. Calibration of the PD probability is similar for LR-based models and \onp (ECE 0.18--0.20 cross-batch; Table~\ref{tab:main}); tree and kernel baselines reach lower ECE only because their probabilities are compressed towards the prevalence, and the three-class MLP is worst calibrated (0.24--0.30)~\cite{guo2017calibration}.

\subsection{Abstention: coverage, decisions and confident false PD labels}
\label{sec:abstention}

\begin{table}[!t]
\caption{Conformal decision behaviour under the cross-batch protocol at two miscoverage levels $\alpha$ (pooled split-conformal; $5\times5$-fold means). ``Decided'' is the fraction of patients receiving a singleton prediction set; ``confident PD label'' is the fraction of each group whose set is exactly \{PD\}; PPV(PD) is the precision of confident PD labels; selective accuracy is the three-way accuracy on decided patients (a decided NDD patient is always an error for the binary model).}
\label{tab:conformal}
\centering\small
\input{tables/tab_conformal_compact}
\end{table}

Within batches, where calibration and test samples are exchangeable, empirical coverage is at or above nominal for every model and $\alpha$ (\onp: 0.91--0.92 at $\alpha=0.1$ in every repeat). Across batches exchangeability is violated and coverage falls 2--7 points short for all models (\onp: 0.85--0.90 at $\alpha=0.1$)---a systematic effect of batch shift that batch-level calibration removes (Section~\ref{sec:triage}). The models differ sharply, however, in what they do with their prediction sets (Table~\ref{tab:conformal}). At $\alpha=0.1$ the binary LR decides 37\% of patients and, in doing so, gives a confident PD label to 19\% of other-NDD patients and 12\% of controls (PPV of its PD labels 0.57); three-class LR is more cautious (20\% decided; 8\% of NDD confidently labelled PD); \onp decides only 3\% of patients and gives a confident PD label to no NDD patient in any repeat. At matched decision rates the contrast persists: at $\alpha=0.3$ \onp decides 42\% of patients (slightly more than binary LR at $\alpha=0.1$) and gives confident PD labels to 3.0\% of NDD patients, 4.8\% of controls and 11.5\% of IPD patients (PPV 0.65), against 19.1\%, 12.2\% and 23.6\% (PPV 0.57) for binary LR; at $\alpha=0.4$ it decides 70\% with 9.4\% of NDD confidently labelled PD, against 36.6\% for binary LR at a comparable 64\% decided. \onp thus confidently diagnoses fewer true PD patients at a given decision rate, and in exchange its confident PD labels are four to six times less likely to land on a patient with a different neurodegenerative disease.

\begin{figure}[!t]
\centering
\includegraphics[width=0.8\linewidth]{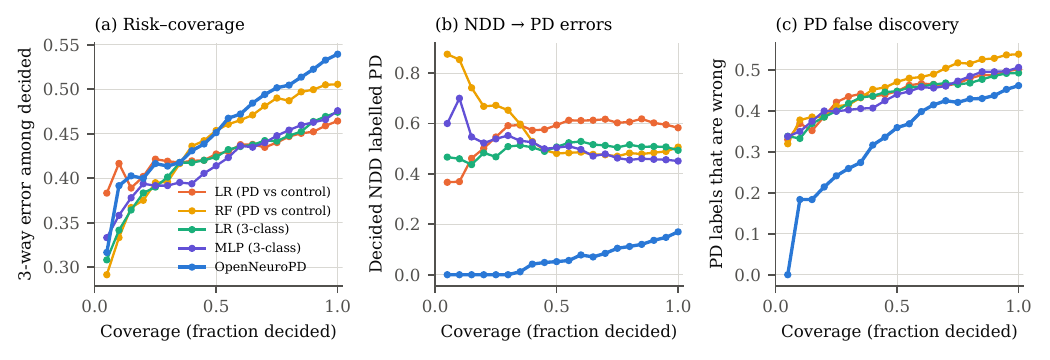}
\caption{Risk--coverage analysis (cross-batch protocol): patients are ranked by maximum class probability and only the most confident fraction (coverage) is decided. (a) Three-way error among decided patients. (b) Fraction of decided other-NDD patients that are labelled PD. (c) Fraction of PD labels that are wrong.}
\label{fig:riskcov}
\end{figure}

The risk--coverage curves (Figure~\ref{fig:riskcov}) make the same point without reference to conformal thresholds. Ranking patients by maximum class probability and deciding only the most confident 10\%, 20\% or 30\%, the binary LR labels 37\%, 50\% and 59\% of the decided NDD patients as PD, and 37--43\% of its PD labels are wrong; \onp labels \emph{none} of the decided NDD patients as PD at these coverages and 18--26\% of its PD labels are wrong. Its three-way error at full coverage is higher than the baselines' (0.54 versus 0.46--0.47), because $p_1p_2$ is structurally smaller than $1-p_1$ and the arg-max under-calls PD when forced to decide every patient; the method is built to abstain, not to maximise full-coverage accuracy.

\subsection{Restoring coverage under batch shift and operating with abstention}
\label{sec:triage}
\textbf{Batch-level calibration.} When the calibration set is drawn from whole training batches instead of random training samples, calibration and test samples become exchangeable at the batch level, and coverage under the cross-batch protocol returns to nominal for every model (Table~\ref{tab:batchcal}): \onp reaches 0.905 at $\alpha=0.1$ (0.90--0.92 across repeats), 0.81 at $\alpha=0.2$ and 0.70 at $\alpha=0.3$, against 0.88, 0.75 and 0.64 with random calibration; the two LR baselines recover in the same way. Thresholds widen accordingly: \onp decides 26\% instead of 42\% of patients at $\alpha=0.3$, and confident PD labels on other NDDs fall from 3.0\% to 0.9\%. Coverage of the IPD class remains below nominal (0.81 at $\alpha=0.1$), because the pooled guarantee is marginal over classes; class-conditional thresholds address this below.

\begin{table}[!t]
\caption{Conformal coverage under the cross-batch protocol with calibration on random training samples or on whole held-out training batches ($5\times5$-fold means). ``IPD cov.'' is coverage of the IPD class; the last two columns give the fraction of patients decided and of other-NDD patients receiving a confident PD label at $\alpha=0.3$.}
\label{tab:batchcal}
\centering\footnotesize
\input{tables/tab_rev_batchcal}
\end{table}

\textbf{Three-tier triage.} A non-singleton prediction set still carries information. Reading each set as \emph{rule in} (set $=\{$PD$\}$), \emph{rule out} (PD not in the set) or \emph{refer} (PD in a set together with another class) gives a triage workflow in which only the third tier needs specialist work-up such as dopamine-transporter imaging (Table~\ref{tab:triage}). At $\alpha=0.1$ with pooled thresholds, \onp makes a tier-1 or tier-2 decision for 31\% of patients rather than 3\%: it rules out PD for 37\% of controls and 27\% of other-NDD patients. Because IPD coverage is below nominal, however, it also rules out 24\% of IPD patients; the negative predictive value of the rule-out tier (0.67) is only modestly above the non-PD prevalence (0.58). Class-conditional thresholds calibrated on held-out batches fix this: the fraction of IPD wrongly ruled out falls to 9.9\%, matching the nominal $\alpha$, while every confident PD label (0.6\% of IPD) is correct and no NDD or control patient is ruled in; the decision yield drops to 13\%. The operating guidance is therefore explicit: run the \emph{rule-out} tier with class-conditional, batch-level thresholds at the miss rate the clinic accepts, run the \emph{rule-in} tier at a larger $\alpha$ when higher yield is needed (with the same class-conditional, batch-level thresholds at $\alpha=0.3$, 12\% of IPD are ruled in against 2.6\% of other-NDD patients and 5.4\% of controls, PPV 0.65), and send the remainder to the refer tier. Given the modest whole-blood signal, this is a prioritisation aid, not a stand-alone rule-out test.

\begin{table}[!t]
\caption{Three-tier triage from conformal prediction sets (cross-batch protocol, $5\times5$-fold means): fraction of each group ruled in (set $=\{$PD$\}$) and ruled out (PD not in the set), fraction of all patients referred, PPV of the rule-in tier and NPV (non-PD fraction) of the rule-out tier. ``Class-cond.'' uses class-conditional thresholds; ``batch-level'' calibrates on held-out training batches.}
\label{tab:triage}
\centering\footnotesize
\setlength{\tabcolsep}{3.5pt}
\input{tables/tab_rev_triage}
\end{table}

\subsection{Secondary groups: genetic PD, carriers and a non-degenerative mimic}
For the groups never used in training (fold- and repeat-averaged, $\alpha=0.1$), neither model recognises \emph{genetic} PD: the 41 PARKIN, PINK1, LRRK2, ATP13A2 or SNCA carriers with PD receive the same mean PD probability as the 22 unaffected carriers (0.41 vs.\ 0.42 for binary LR; 0.20 vs.\ 0.20 for \onp). The binary baseline is confidently wrong on 15\% of unaffected carriers, whereas \onp abstains on 96--98\% and never gives a confident PD label; for dopa-responsive dystonia, a non-degenerative mimic, both assign low PD probabilities (0.26, 0.16) and \onp abstains on 93\%.

\subsection{Ablations}
\label{sec:ablation}
Table~\ref{tab:ablation} isolates the three design elements. Removing the \emph{orthogonality} penalty leaves PD-versus-control discrimination unchanged (0.619 vs.\ 0.614 cross-batch) but costs most of the specificity: IPD-versus-NDD AUROC falls from 0.564 to 0.535 (cross-batch) and from 0.628 to 0.576 (within-batch), and the NDD false-positive rate rises from 0.07 to 0.10. Removing the \emph{contrastive} terms degrades both stages (PD-versus-control 0.592, pathological-versus-control 0.580 cross-batch), so the supervised contrastive objective is what lets the small-sample encoders learn; specificity is retained (0.550) because orthogonality is still active. Replacing the \emph{hierarchy} by a flat three-class head on the same latents leaves the AUROCs unchanged (0.618/0.567 cross-batch) but changes the decisions entirely: at $\alpha=0.3$ the flat variant gives confident PD labels to 27\% of other-NDD patients (full model: 3\%), and 39--44\% of its decided NDD patients at 20--30\% risk--coverage are labelled PD (full model: 0\%). The hierarchy therefore drives the near-elimination of confident false PD calls; orthogonality and contrastive training drive the quality of the PD-specific score.

\begin{table}[!t]
\caption{Ablation of \onp (cross-batch protocol; within-batch values in parentheses; mean over $5\times5$ folds).}
\label{tab:ablation}
\centering\footnotesize
\input{tables/tab_ablation_both}
\end{table}

\subsection{Robustness to mimic composition}
\label{sec:mimic}
Because HD contributes 27 of the 47 class-2 samples, Table~\ref{tab:mimic} repeats the key specificity metrics against the \emph{atypical} mimics alone (MSA, PSP, CBD, PDD; $n=20$). The pattern of Section~\ref{sec:discrimination} survives: the binary classifier ranks atypical patients \emph{above} IPD (AUROC 0.40) and labels 26\% of them PD at 90\% control specificity, whereas \onp reaches 0.53 with a false-positive rate of 0.10, and at $\alpha=0.3$ gives a confident PD label to 3\% of atypical patients against 65\% (binary LR) and 42\% (three-class LR). The discrimination gain over chance is not significant ($p=0.61$), so the atypical-mimic result is again one of \emph{confidence}, not separation. Re-weighting the rarer mimics leaves AUROCs unchanged and lowers the atypical false-positive rate to 0.07. Removing HD from training altogether also leaves the atypical results essentially unchanged (AUROC 0.54, false-positive rate 0.12, 7\% confidently labelled PD), and when HD patients are then scored as an \emph{unseen} disorder, none receives a confident PD label and the model abstains on 99\% of them at $\alpha=0.1$; their mean PD probability (0.26) lies between that of controls (0.23) and IPD (0.30). The specificity of \onp is therefore not an artefact of HD dominating the mimic class.

\begin{table}[!t]
\caption{Specificity against atypical mimics (MSA, PSP, CBD, PDD; HD excluded) under the cross-batch protocol. AUROCs use repeat-averaged out-of-fold PD probabilities; $p$ is the Mann--Whitney test of IPD versus atypical scores; operating-point rates are means over repeats; the last column is the fraction of atypical patients with a confident PD label at $\alpha=0.3$. ``Mimic re-weighting'' uses tempered inverse-frequency weights within class 2; ``HD unseen'' removes HD from training.}
\label{tab:mimic}
\centering\footnotesize
\setlength{\tabcolsep}{3.5pt}
\input{tables/tab_rev_mimic}
\end{table}

\subsection{Cross-platform transfer and multi-cohort training}
\label{sec:external}
Table~\ref{tab:external} reports models trained on GSE99039 and applied, after within-cohort standardisation, to GSE6613 (HG-U133A), whose AD, PSP, MSA and CBD samples were never seen in training. PD-versus-control discrimination transfers weakly for every model (AUROC 0.59--0.61; \onp 0.585\,$\pm$\,0.069; 0.597\,$\pm$\,0.038 on GSE72267), and the PD-versus-other specificity learned on GSE99039 does \emph{not} transfer (\onp 0.475, binary LR 0.523). What transfers is the abstention behaviour: \onp gives a confident PD label to 0.6\% of the other-disorder patients and no control, against 18\% and 11\% for the binary classifier, but also to only 0.8\% of PD patients---under a platform and laboratory shift the conformal layer recognises that the evidence is weak for almost everyone and abstains on 87\% of the cohort (96\% on GSE72267). Adding GSE72267 (a second laboratory and array generation) to training improves PD-versus-control transfer for every model (\onp 0.636, three-class LR 0.654) and is the only setting in which the \onp false-positive rate on other disorders falls (0.21 to 0.16, while the baselines rise to 0.26--0.27), but PD-versus-other AUROC stays at chance. Platform diversity in training thus helps generalisation of the disease signal; specificity against unseen mimics on a new platform will require training cohorts that contain such mimics.

\begin{table}[!t]
\caption{Transfer to GSE6613 (HG-U133A; 50 PD, 22 controls and 33 other disorders---AD, PSP, MSA, CBD, ET---never seen in training) after training on GSE99039 alone or on GSE99039 together with GSE72267 (five fit/calibration splits; mean $\pm$ SD). Sensitivity and FPR on other disorders at 90\% control specificity; confident labels and abstention at $\alpha=0.1$.}
\label{tab:external}
\centering\footnotesize
\setlength{\tabcolsep}{3.5pt}
\input{tables/tab_rev_external}
\end{table}

\subsection{What the two branches use}
\label{sec:pathways}
Integrated-gradient attributions of the stage-1 and stage-2 logits are only moderately correlated across the 2,000 input genes (Spearman $\rho=0.40$; 70 of the two top-200 lists shared), so the branches overlap but are not interchangeable. Both lists are dominated by innate-immune and granulocyte programmes---antimicrobial peptides, complement and neutrophil degranulation are over-represented in both (FDR $<0.1$), and the strongest attributions belong to acute-phase and myeloid genes (\emph{ORM1}, \emph{S100B}, \emph{CFD}, \emph{SLPI}, \emph{CD177}, \emph{MMP9})---consistent with a whole-blood signal that is largely a shift in leukocyte composition~\cite{craig2021rna} and with the generalisation of control-trained classifiers to other NDDs. Genes used \emph{preferentially} by the specific branch form no enriched pathway (FDR $<0.1$) but include mitochondrial genes (\emph{SDHD}, \emph{ABCB10}), the ER-stress sensor \emph{ERN1}, \emph{TLR6} and \emph{CD163}; both branches rank \emph{KANSL1-AS1}, from the 17q21.31 \emph{MAPT}/\emph{KANSL1} region associated with PD and PSP risk, among their top genes. The specific branch therefore reads a different combination of largely immune genes rather than a distinct mechanism; Section~\ref{sec:discussion} discusses how to sharpen it.

%% file: tables/tab_main_both.tex
\begin{tabular}{lcccccc}
\toprule
 & \multicolumn{2}{c}{AUROC} & \multicolumn{2}{c}{At 90\% control spec.} & IPD vs.\ NDD & \\
\cmidrule(lr){2-3}\cmidrule(lr){4-5}
Model & PD vs.\ control & PD vs.\ other NDD & Sens.\ IPD & FPR other NDD & $p$ (MWU) & ECE \\
\midrule
LR, PD vs.\ control & 0.62\,$\pm$\,0.03 (0.69) & 0.51\,$\pm$\,0.03 (0.56) & 0.20 (0.28) & 0.17 (0.23) & 0.899 (0.133) & 0.20 (0.16) \\
RF, PD vs.\ control & 0.58\,$\pm$\,0.02 (0.66) & 0.51\,$\pm$\,0.03 (0.54) & 0.19 (0.24) & 0.13 (0.17) & 0.775 (0.370) & 0.09 (0.07) \\
SVM, PD vs.\ control & 0.56\,$\pm$\,0.02 (0.65) & 0.49\,$\pm$\,0.02 (0.50) & 0.21 (0.25) & 0.13 (0.21) & 0.699 (0.922) & 0.09 (0.06) \\
LR, 3-class & 0.61\,$\pm$\,0.02 (0.68) & 0.55\,$\pm$\,0.04 (0.63) & 0.20 (0.27) & 0.13 (0.16) & 0.260 (0.0021) & 0.19 (0.15) \\
MLP, 3-class & 0.61\,$\pm$\,0.02 (0.70) & 0.55\,$\pm$\,0.02 (0.59) & 0.21 (0.31) & 0.14 (0.20) & 0.160 (0.012) & 0.30 (0.24) \\
\textbf{\onp\ (full)} & 0.61\,$\pm$\,0.02 (0.70) & 0.56\,$\pm$\,0.03 (0.63) & 0.18 (0.29) & 0.07 (0.14) & 0.102 (0.0012) & 0.18 (0.18) \\
\bottomrule
\end{tabular}

%% file: tables/tab_conformal_compact.tex
\begin{tabular}{llccccccc}
\toprule
 & & & & \multicolumn{3}{c}{Confident PD label given to} & & \\
\cmidrule(lr){5-7}
Model & $\alpha$ & Coverage & Decided & IPD & other NDD & control & PPV(PD) & Sel.\ acc. \\
\midrule
LR, PD vs.\ control & 0.1 & 0.87 & 0.37 & 0.24 & 0.19 & 0.12 & 0.56 & 0.58 \\
 & 0.3 & 0.65 & 0.86 & 0.50 & 0.51 & 0.32 & 0.51 & 0.55 \\
LR, 3-class & 0.1 & 0.86 & 0.20 & 0.13 & 0.08 & 0.06 & 0.61 & 0.60 \\
 & 0.3 & 0.65 & 0.69 & 0.38 & 0.34 & 0.23 & 0.53 & 0.55 \\
\textbf{\onp\ (full)} & 0.1 & 0.88 & 0.03 & 0.01 & 0.00 & 0.00 & 0.70 & 0.64 \\
 & 0.3 & 0.64 & 0.42 & 0.12 & 0.03 & 0.05 & 0.65 & 0.53 \\
\bottomrule
\end{tabular}

%% file: tables/tab_rev_batchcal.tex
\begin{tabular}{llcccccc}
\toprule
 & & \multicolumn{3}{c}{Coverage (target $1-\alpha$)} & IPD cov. & \multicolumn{2}{c}{$\alpha=0.3$} \\
\cmidrule(lr){3-5}\cmidrule(lr){7-8}
Model & Calibration & 0.90 & 0.80 & 0.70 & $\alpha=0.1$ & decided & NDD$\to$PD \\
\midrule
LR, PD vs.\ control & random & 0.87 & 0.76 & 0.65 & 0.85 & 0.86 & 0.51 \\
 & batch & 0.89 & 0.80 & 0.69 & 0.88 & 0.76 & 0.46 \\
LR, 3-class & random & 0.86 & 0.74 & 0.65 & 0.89 & 0.69 & 0.34 \\
 & batch & 0.89 & 0.79 & 0.69 & 0.92 & 0.53 & 0.23 \\
\onp & random & 0.88 & 0.75 & 0.64 & 0.76 & 0.42 & 0.03 \\
 & batch & 0.90 & 0.81 & 0.70 & 0.81 & 0.26 & 0.01 \\
\bottomrule
\end{tabular}

%% file: tables/tab_rev_triage.tex
\begin{tabular}{llccccccccc}
\toprule
 & & \multicolumn{3}{c}{Tier 1: rule in PD} & \multicolumn{3}{c}{Tier 2: rule out PD} & Tier 3 & & \\
\cmidrule(lr){3-5}\cmidrule(lr){6-8}\cmidrule(lr){9-9}
Model & $\alpha$ & IPD & NDD & control & control & NDD & IPD & refer (all) & PPV & NPV \\
\midrule
LR, PD vs.\ control & 0.1 & 0.24 & 0.19 & 0.12 & 0.24 & 0.15 & 0.15 & 0.63 & 0.56 & 0.67 \\
 & 0.3 & 0.50 & 0.51 & 0.32 & 0.54 & 0.33 & 0.36 & 0.14 & 0.51 & 0.66 \\
\onp & 0.1 & 0.01 & 0.00 & 0.00 & 0.37 & 0.27 & 0.24 & 0.69 & 0.70 & 0.67 \\
 & 0.3 & 0.12 & 0.03 & 0.05 & 0.72 & 0.64 & 0.55 & 0.28 & 0.65 & 0.64 \\
\onp, class-conditional & 0.1 & 0.01 & 0.00 & 0.00 & 0.20 & 0.13 & 0.13 & 0.83 & 0.62 & 0.67 \\
 & 0.3 & 0.18 & 0.10 & 0.09 & 0.50 & 0.38 & 0.33 & 0.46 & 0.59 & 0.67 \\
\onp, batch-level + class-cond. & 0.1 & 0.01 & 0.00 & 0.00 & 0.17 & 0.03 & 0.10 & 0.87 & 1.00 & 0.68 \\
 & 0.3 & 0.12 & 0.03 & 0.05 & 0.41 & 0.33 & 0.27 & 0.58 & 0.65 & 0.66 \\
\bottomrule
\end{tabular}

%% file: tables/tab_ablation_both.tex
\begin{tabular}{lcccccc}
\toprule
\onp\ variant & AUROC PD/ctrl & AUROC PD/NDD & AUROC path./ctrl & FPR NDD @90\% & $p$ IPD vs.\ NDD & ECE \\
\midrule
w/o hierarchy (flat head) & 0.618 (0.688) & 0.567 (0.616) & 0.626 (0.693) & 0.08 (0.16) & 0.088 (0.0017) & 0.268 (0.209) \\
w/o contrastive loss & 0.592 (0.667) & 0.550 (0.608) & 0.580 (0.654) & 0.09 (0.09) & 0.090 (0.0016) & 0.210 (0.195) \\
w/o orthogonality & 0.619 (0.701) & 0.535 (0.576) & 0.618 (0.708) & 0.10 (0.16) & 0.222 (0.0067) & 0.306 (0.264) \\
\textbf{full model} & 0.614 (0.698) & 0.564 (0.628) & 0.611 (0.701) & 0.07 (0.14) & 0.102 (0.0012) & 0.181 (0.176) \\
\bottomrule
\end{tabular}

%% file: tables/tab_rev_mimic.tex
\begin{tabular}{lcccccccc}
\toprule
 & \multicolumn{4}{c}{AUROC / test (pooled over repeats)} & \multicolumn{3}{c}{At 90\% control spec.} & Conf.\ PD \\
\cmidrule(lr){2-5}\cmidrule(lr){6-8}\cmidrule(lr){9-9}
Model & PD/ctrl & PD/atypical & $p$ (MWU) & PD/HD & Sens. & FPR atyp. & FPR HD & atyp., $\alpha{=}0.3$ \\
\midrule
LR, PD vs.\ control & 0.63 & 0.40 & 0.133 & 0.59 & 0.20 & 0.26 & 0.10 & 0.65 \\
LR, 3-class & 0.63 & 0.49 & 0.933 & 0.60 & 0.20 & 0.15 & 0.11 & 0.42 \\
\onp & 0.63 & 0.53 & 0.613 & 0.61 & 0.18 & 0.10 & 0.04 & 0.03 \\
\onp, mimic re-weighting & 0.62 & 0.53 & 0.636 & 0.61 & 0.17 & 0.07 & 0.05 & 0.03 \\
\onp, HD unseen in training & 0.62 & 0.54 & 0.537 & unseen & 0.21 & 0.12 & -- & 0.07 \\
\bottomrule
\end{tabular}

%% file: tables/tab_rev_external.tex
\begin{tabular}{llccccccc}
\toprule
 & & \multicolumn{2}{c}{AUROC on GSE6613} & \multicolumn{2}{c}{@90\% spec.} & \multicolumn{2}{c}{Confident PD} & \\
\cmidrule(lr){3-4}\cmidrule(lr){5-6}\cmidrule(lr){7-8}
Training cohorts & Model & PD/ctrl & PD/other & Sens. & FPR other & PD & other & Abstain \\
\midrule
GSE99039 & LR, PD vs.\ control & 0.61\,$\pm$\,0.04 & 0.52\,$\pm$\,0.03 & 0.23 & 0.22 & 0.21 & 0.18 & 0.60 \\
 & LR, 3-class & 0.60\,$\pm$\,0.03 & 0.53\,$\pm$\,0.04 & 0.21 & 0.16 & 0.11 & 0.11 & 0.75 \\
 & \onp & 0.58\,$\pm$\,0.07 & 0.48\,$\pm$\,0.02 & 0.24 & 0.21 & 0.01 & 0.01 & 0.87 \\
\addlinespace[2pt]
GSE99039\,+\,GSE72267 & LR, PD vs.\ control & 0.63\,$\pm$\,0.03 & 0.47\,$\pm$\,0.06 & 0.19 & 0.26 & 0.19 & 0.27 & 0.58 \\
 & LR, 3-class & 0.65\,$\pm$\,0.04 & 0.50\,$\pm$\,0.04 & 0.24 & 0.27 & 0.10 & 0.18 & 0.77 \\
 & \onp & 0.64\,$\pm$\,0.04 & 0.46\,$\pm$\,0.04 & 0.20 & 0.16 & 0.02 & 0.01 & 0.87 \\
\bottomrule
\end{tabular}

%% file: sections/discussion.tex
\section{Discussion}
\label{sec:discussion}

\paragraph{What the results do and do not show.}
The central claim is narrow and, we believe, robust: when a blood-transcriptome model is asked the differential question---Parkinson's disease or another neurodegenerative disorder?---learning a PD-specific representation separately from the shared neurodegeneration signal, deciding hierarchically and abstaining conformally gives four to six times fewer confident false PD calls on MSA, PSP and HD than a closed-world classifier, at comparable PD-versus-control AUROC and at the cost of committing to fewer patients. It holds when HD is down-weighted or removed from training (Section~\ref{sec:mimic}). We do \emph{not} claim that whole-blood expression is today a strong diagnostic test: under cross-batch validation every model reaches a PD-versus-control AUROC of only 0.56--0.62, and the IPD-versus-atypical AUROC of \onp (0.53) is not significantly above chance. The value of the system lies in the sign of its errors---it is far more likely to say ``refer'' than ``Parkinson's'' to a patient with MSA---which is the right asymmetry for a tool that supports a movement-disorders specialist~\cite{kompa2021second}.

\paragraph{Clinical use despite high abstention.}
A 97\% abstention rate at $\alpha=0.1$ sounds prohibitive, but abstention is not one outcome. The three-tier reading of the prediction sets (Section~\ref{sec:triage}) turns the same model into a triage aid that resolves a third of patients at $\alpha=0.1$ and more at larger $\alpha$, and it makes the operating choice explicit: a clinic fixes the miss rate it accepts for the rule-out tier (guaranteed per class by class-conditional thresholds), chooses a separate, larger $\alpha$ for the rule-in tier if it needs yield, and routes the refer tier to dopamine-transporter imaging or specialist follow-up. Because thresholds are set on a calibration set, they can be re-tuned for a new site from local samples without retraining.

\paragraph{Batch effects and cross-platform generalisation.}
Batch and diagnosis are confounded in GSE99039, so label-free batch centring removed the disease signal and label-aware correction such as ComBat~\cite{johnson2007combat} would leak labels; we therefore evaluate across held-out batches. There, the loss of conformal coverage proved a calibration problem: calibrating on held-out batches restores it for every model, a practical recipe for multi-centre deployment. When shift is between platforms rather than batches, weighted conformal prediction under covariate shift~\cite{tibshirani2019covariate,barber2023beyond}, with likelihood-ratio weights from a site classifier, is the principled extension. Cross-platform \emph{discrimination}, by contrast, did not transfer, and adding a second cohort and platform to training helped only partially (Section~\ref{sec:external}); larger, platform-diverse training sets are required, not better calibration.

\paragraph{Mimic composition and biological specificity.}
Re-weighting the rarer mimics and holding HD out of training left the specificity gains intact, so they are not an artefact of HD dominance; but eight MSA, eight PSP and two CBD samples cannot support disorder-level claims, and every MSA/PSP/CBD statistic here is a false-positive rate of a PD decision. The PD-specific branch, likewise, lacks a distinct enriched pathway and draws on the same innate-immune programmes as the shared branch, consistent with a whole-blood signal that is largely a shift in leukocyte composition~\cite{craig2021rna}. Two extensions follow: regress estimated cell-type proportions~\cite{newman2015cibersort} out of the input or add them as a nuisance branch, so that the specific latent is forced to explain within-cell-type expression; and restrict the specific branch to pathway-level inputs, which would make its attributions directly testable.

\paragraph{Limitations and data needed.}
(i)~All conclusions rest on one large array cohort and two small external ones; the reviewers' call for larger and more diverse validation is the most important next step, ideally with whole-blood RNA-seq cohorts that include atypical parkinsonism profiled in the same batches as PD. (ii)~The idiopathic signature does not generalise to monogenic PD, for any model. (iii)~Loss weights, latent size and training length were fixed a priori; tuning on 47 mimics would invite optimism. (iv)~Our cohort definition and within-batch results replicate the original study~\cite{shamir2017blood} (47 versus 48 NDD; binary-baseline $p=0.13$--$0.90$ versus their $0.58$), but its 100-probe classifier itself was not re-implemented. The recipe---decorrelated shared and specific representations, a hierarchical decision and calibrated abstention---applies wherever a target disease shares a biological background with rarer mimics.

%% file: sections/conclusion.tex
\section{Conclusion}
We reframed blood-based PD diagnosis as an open-world differential problem and proposed \onp, which separates shared from PD-specific evidence, decides hierarchically and abstains conformally. On the largest public PD blood-transcriptome cohort it reverses the specificity failure of closed-world classifiers: at matched decision rates its confident PD labels fall on MSA, PSP or HD patients four to six times less often than a binary classifier's, with PD-versus-control discrimination preserved and the effect surviving the down-weighting or removal of Huntington's disease. Calibrating on held-out batches restores nominal conformal coverage under laboratory shift, and reading the prediction sets as rule-in, rule-out and refer tiers turns a high abstention rate into a tunable triage workflow. Discrimination and mimic specificity do not yet transfer across array platforms, so larger, platform-diverse cohorts that include atypical parkinsonism are the next requirement. Code, every out-of-fold prediction and all result tables are released.

\begin{acks}
This work was supported by the Dubai Future Foundation RDI Program
under award 2025/DRDI0560. The views and conclusions presented in this
article are those of the authors.
\end{acks}